# First-Gap Magnon Topology in Ferromagnetic Skyrmion Crystals

Bilal Jabakhanji[1*] and Doried Ghader[1]

[1] College of Engineering and Technology, American University of the Middle East, Egaila 54200, Kuwait

* bilal.jabakhanji@aum.edu.kw

## Abstract

**Earlier calculations for ferromagnetic skyrmion crystals (SkXs) on triangular lattices with nearest-neighbor exchange and interfacial Dzyaloshinskii–Moriya interaction generally found a trivial first magnon gap in the parameter ranges studied. Here we show that lowering the magnetic field below the formation field at fixed skyrmion density drives successive topological inversions of the two lowest magnon bands, even without single-ion anisotropy. We use the skyrmion density at the formation field to set the magnetic period for linear spin-wave calculations. On representative triangular and honeycomb branches, the Chern numbers of the two lowest magnon bands evolve from $(0,0)$ to $(-2,+2)$ and subsequently to $(+1,-1)$. These successive band inversions occur at two inequivalent corners and three edge midpoints of the magnetic Brillouin zone, where the modes exchange dipolar and quadrupolar character. Where a common bulk gap exists, the strip spectra show two net chiral crossings per edge and, at lower fields, one crossing of opposite chirality. At fixed magnetic period, the field can thus reverse the predicted net direction of magnon edge propagation without changing the skyrmion density or real-space topological charge.**

## 1 Introduction

In chiral magnets, competition among exchange, the Dzyaloshinskii–Moriya interaction (DMI), magnetic anisotropy and an external field can stabilize nanoscale spin textures known as magnetic skyrmions [1–7]. Following their theoretical prediction [1, 2] and experimental observation in periodic skyrmion crystals (SkXs) [3, 4], skyrmions have attracted interest in spintronics and magnonics because of their topology, small size and sensitivity to external control [5–7]. The noncollinear spin texture of a SkX acts as a periodic potential for magnons, the quanta of spin waves [8–10]. The resulting magnon bands can acquire Berry curvature and nonzero Chern numbers [11–18].

The topology of these bands has direct consequences for transport in insulating magnets, where magnons carry angular momentum without an electric current [8–10]. When the bands below a common gap have a nonzero cumulative Chern number, bulk–boundary correspondence predicts an imbalance between edge modes propagating in opposite directions. The resulting net chirality offers a means of controlling spin and heat transport [11–16].

In ferromagnetic (FM) SkXs, the low-energy excitations include clockwise (CW), counterclockwise (CCW), breathing (Br) and distortion modes, first identified theoretically [19, 20] and later observed experimentally in chiral magnets [21–23]. The influence of the noncollinear texture on magnon motion is also evident in neutron-scattering spectra of a skyrmion lattice, which are consistent with emergent magnon Landau levels associated with its real-space topological winding [24]. Within the periodic SkX, the collective modes hybridize into magnon bands whose topology can be characterized by their Berry curvature, Chern numbers and edge spectra [17, 18, 25–29].

Which of the resulting magnon gaps host chiral edge states depends on the underlying magnetic structure. For triangular ferromagnetic SkXs with interfacial DMI, earlier calculations found a trivial first gap and chiral edge states in higher gaps over the parameter ranges examined [25, 26]. Díaz et al. [26] showed that increasing the magnetic field causes the Br and CCW modes to exchange order at the magnetic Brillouin-zone center. The third gap closes and reopens at this inversion, reducing the net number of chiral edge crossings in that gap to zero. More generally, Ref. [30] classified the field-driven Br–CCW transitions in both triangular and honeycomb SkXs, establishing their dependence on DMI and magnetic anisotropy.

Chiral edge states can occur in the first gap of antiferromagnetic SkXs [31] and of ferromagnetic SkXs on the honeycomb lattice [32]. On triangular lattices, four-spin interactions can stabilize zero-field SkXs with topological magnon bands [33], and frustrated exchange can give rise to bands with nonzero Chern numbers inside the first magnon gap [34]. Magnon–phonon hybridization can also generate low-energy topology when the uncoupled magnon bands are trivial [35]. For larger triangular SkXs at $d/J=0.1$, however, Ref. [18] reported a change in the lowest-band Chern number from 0 to +1 as the magnetic field increased and the magnetic period decreased. Since both quantities varied simultaneously, their respective contributions to the change in topology could not be distinguished. This raises the question of whether the magnetic field alone can drive topological transitions at fixed skyrmion density.

To identify the field range in which such transitions might occur, we need to understand how the magnetic field, DMI and anisotropy affect the ordering and topology of the low-energy bands [26–30]. Using the stereographic projection approach developed in Ref. [27], Timofeev et al. traced the field-driven Br–CCW inversion [28]. Uniaxial anisotropy shifts the critical field and can move this transition into or out of the SkX stability window [29]. The spin-wave spectrum also depends on the stationary texture and its period, both of which can vary with the preparation history even at fixed Hamiltonian parameters.

This dependence on preparation is especially relevant below the fields at which earlier studies readily obtained compact SkXs [25, 26, 30]. Changing the skyrmion number can require local unwinding of the spin texture [36, 37], and an existing SkX can persist beyond its equilibrium stability range [38, 39]. Indeed, protocols involving magnetic fields, electric fields and temperature variations have produced long-lived metastable SkXs in several magnets [40–42]. Once an ordered SkX has formed, a field sweep may therefore reach states that are difficult to prepare by direct cooling at the target field.

We use this persistence to isolate the effect of the field on the first magnon gap in triangular and honeycomb SkXs. Starting from a compact SkX at the formation field $B_{min}$, we lower the field in steps and use each spin configuration to initialize the next step, a procedure we call field continuation. For the linear spin-wave calculations, we use the skyrmion density at formation to select a commensurate magnetic period and hold it fixed as the field decreases. On representative branches of both lattices, the two lowest bands then exhibit the successive Chern pairs $(C_1,C_2)=(0,0)$, $(-2,+2)$ and $(+1,-1)$.

The change in the first-band Chern number from −2 to +1 predicts a reversal of net edge propagation wherever a common bulk gap exists. Both the skyrmion density and the real-space topological charge remain fixed during this reversal. On the honeycomb lattice, Ref. [32] identified successive first-gap topological transitions at finite single-ion anisotropy, whereas the first magnon gap remained trivial in the triangular SkXs examined there. Extending the field range below formation reveals the same sequence on both lattices at zero single-ion anisotropy. The two lowest bands exchange dipolar and quadrupolar character at the magnetic zone corners and edge midpoints, away from the zone center where the breathing and counterclockwise modes invert [30]. We also compare neighboring commensurate periods to assess how sensitive the predicted transitions are to the period set by the preparation (Sec. S11). Sections, figures and tables with the prefix S are in the Supplementary Information.

## 2 Model and methods

We study Néel-type FM SkXs on triangular and honeycomb spin lattices using the atomistic Hamiltonian

$$H=-J\sum_{\langle i,j\rangle} S_i\cdot S_j-\sum_{\langle i,j\rangle} d_{ij}\cdot S_i\times S_j-A\sum_i (S_i^z)^2-g\mu_B B\sum_i S_i^z \tag{1}$$

where $J>0$ is the nearest-neighbor FM exchange, $B$ is the perpendicular magnetic field, and $A$ denotes easy-axis single-ion anisotropy. The interfacial DMI vector is $d_{ij}=-d(\hat{z}\times\hat{\delta}_{ij})$, with $\hat{\delta}_{ij}$ the unit vector from site $i$ to site $j$. We count each nearest-neighbor bond once and check the DMI sign against both the interaction tensors and the torques on the simulated spins (Secs. S1 and S3). Unless otherwise stated, the periodic calculations use $S=1$, $J=1$ meV, an effective magnetic moment $g\mu_B S=1\mu_B$ ($g=1$ in this model), $A=0$, and $0.3\le d/J\le 1.0$. The reduced field is $b=\mu_B B/J=0.05788\,B$ for $B$ expressed in tesla. To give both lattices the same Bravais translation length, we set the nearest-neighbor distances on the triangular and honeycomb lattices to 1 nm and $1/\sqrt{3}$ nm, respectively. We use these parameters to set the energy and length scales of the model without fitting them to a particular material.

We generate the magnetic configurations with the atomistic spin-simulation package VAMPIRE [43], which integrates the stochastic Landau–Lifshitz–Gilbert equation using the Heun method with the time steps given in Table S1. We impose in-plane periodic boundary conditions on samples containing 19,760 spins on the triangular lattice and 13,200 on the honeycomb lattice. For direct cooling, we initialize the spins randomly at 20 K, equilibrate for 10 ps and cool toward zero temperature over 3 ns with a Gaussian cooling parameter of 1 ns.

From these cooling runs we identify the formation field $B_{min}$ as the lowest sampled field at which we select a predominantly ordered SkX for continuation. We allow positional disorder but favor compact skyrmions over stripe-like domains. This threshold depends on the field sampling and preparation history and does not define a thermodynamic phase boundary (Tables S1–S3).

We then lower the field from $B_{min}$ in nominal steps of 0.05 T, initializing each near-zero-temperature simulation with the preceding configuration. Since each step lasts a finite time, the resulting snapshot need not represent a stationary minimum at zero temperature.

Figure 1 compares field continuation with direct cooling at $A=0$ and $d/J=0.3$ on the triangular [Fig. 1(a–c)] and honeycomb [Fig. 1(d–f)] lattices. Starting from compact SkXs at $B_{min}=0.85$ T and 0.55 T [Figs. 1(a) and 1(d)], we lower the field to $B=0.20$ T and 0.10 T [Figs. 1(b) and 1(e)], respectively. On both lattices, the continued texture retains all its compact skyrmions, some of them elliptical, and shows no stripe-like domains, whereas direct cooling at the same final fields produces stripe-like domains with few compact regions [Figs. 1(c) and 1(f), Table S2]. This comparison shows that an established SkX can persist at fields where it is difficult to form one from randomly oriented spins, although neither protocol establishes global thermodynamic equilibrium.

Even when the skyrmions persist, stochastic nucleation can leave the crystal imperfectly ordered while preserving a well-defined characteristic period [44–46]. Following Ref. [32], we construct a commensurate cell for the spin-wave calculation by first estimating the mean period $L_0$ in Bravais translations from the skyrmion count at formation. We select the nearest commensurate period $L$ to approximate the simulated skyrmion density and hold this period fixed throughout the field sweep (Sec. S2). The magnetic unit cells contain $N=L^2$ spins for the triangular lattice and $N=2L^2$ spins for the honeycomb lattice. We initialize the spins with field-dependent radial profiles and then allow every spin to relax at fixed unit length. Each cell contains one skyrmion, so fixing the period holds both the skyrmion density and the magnetic Brillouin zone constant along a branch. To compare the two sweep directions at this fixed period, we perform a separate series of zero-temperature minimizations of periodic SkXs, first decreasing and then increasing the field without changing its sign (Sec. S10).

To track the real-space topology of the texture as the field varies, we calculate the skyrmion charge $Q=\Sigma\omega/(4\pi)$ from the oriented solid angles $\omega$ subtended by neighboring spins, using counterclockwise-oriented triangles in the $xy$ plane. The periodic triangular magnetic cell has $Q=-1$, while evaluating the charge separately on the two triangular sublattices of the honeycomb lattice gives $Q=-1$ on each. Both sublattices trace the same skyrmion, so we count its charge once (Sec. S2).

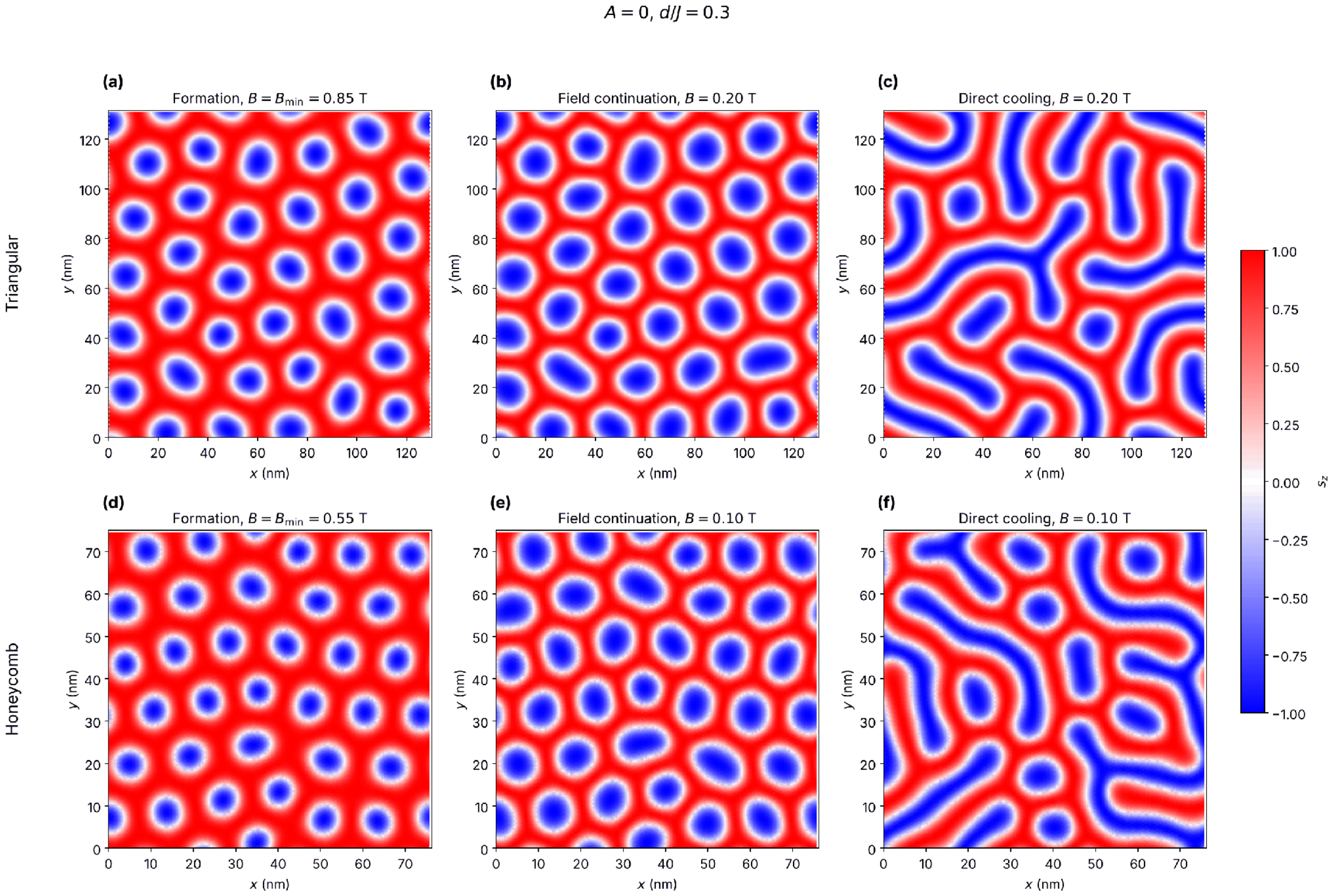

Figure 1. Comparison of field continuation and direct cooling on the triangular (a–c) and honeycomb (d–f) lattices at $A=0$ and $d/J=0.3$. Panels (a) and (d) show the compact FM SkXs selected at the respective formation fields $B_{min}=0.85$ T and 0.55 T. Panels (b) and (e) show the same systems after the field is lowered to $B=0.20$ T and 0.10 T, respectively, while panels (c) and (f) show independent direct cooling at those final fields. The common color scale gives the out-of-plane spin component $s_z$. All panels show full, unmodified VAMPIRE spin snapshots. The honeycomb simulation box (76 × 75 $nm^2$) is smaller than the triangular box (130 × 132 $nm^2$).

To assess how closely the periodic cells represent the simulated textures, we compare their magnetizations, energies and periods. The median absolute difference in normalized magnetization is $3.0\times10^{-3}$, and the absolute energy difference is below $2.72\times10^{-3}$ meV per spin. Relative to the integer period, the count-based estimate at formation differs by at most 6.3% and the Fourier estimate for the sampled snapshots by at most about 5% (Fig. S1 and Table S3). Although the residual torques are consistent with thermal fluctuations, we also tested whether further relaxation would change the period. We relaxed selected snapshots at $d/J=0.9$ and 1 in the full simulation box without constraining the period. All retained their charge, and their periods changed by less than 2% (Sec. S3). In the separately minimized periodic textures used for the spin-wave calculations, the representative crossings at $K$ and $K'$ are related by rotation symmetry.

Before calculating the spectrum, we test the stationarity of each periodic texture. For unit spins $s_i$, the effective field in energy units is $h_i=-\frac{\partial H}{\partial s_i}$, giving the stationarity condition $h_i-(s_i\cdot h_i)s_i=0$. We evaluate the residual transverse fields and, at the sampled momenta, check the positivity of the constrained Bloch Hessian and the separation of the bands (Sec. S4).

We then expand the Hamiltonian around each stationary noncollinear configuration in local spin frames using the Holstein–Primakoff formalism [25, 26, 31, 47–50]. We obtain the magnon energies and eigenvectors by paraunitary diagonalization of the resulting quadratic bosonic Hamiltonian [51]. In the equivalent eigenvalue formulation, we solve $G H_k u_n(k)=E_n(k)u_n(k)$, with metric normalization $u_n^{\dagger} G u_m=\delta_{nm}$ for positive-energy modes. Here, $H_k$ is the constrained Bloch Hessian and $G$ has $2\times 2$ diagonal blocks $G_i=\begin{pmatrix} 0 & i \\ -i & 0 \end{pmatrix}$ in right-handed local frames $(e_i^1, e_i^2, s_i)$.

From the eigenvectors of the $n$th positive-energy magnon band, we calculate the Berry connection $A_n(k)=i u_n^{\dagger} G \nabla_k u_n$ and hence the Berry curvature $\Omega_n(k)=[\nabla_k \times A_n(k)]_z$. The band Chern number $C_n=\frac{1}{2\pi}\int\limits_{MBZ}\Omega_n d^2k$ follows by integration over the magnetic Brillouin zone (MBZ). We focus on the two lowest positive-energy magnon bands, $E_1(k)$ and $E_2(k)$, and denote their respective Chern numbers by $(C_1, C_2)$. We evaluate Chern numbers from gauge-invariant plaquette phases [52] on a right-handed reciprocal mesh using the bosonic metric and reciprocal-boundary sewing phases (Sec. S5).

Assigning Chern numbers to individual bands and identifying a common bulk gap require different measures of band separation. We define the minimum direct gap between the two lowest bands as $\Delta_{dir}=min_k[E_2(k)-E_1(k)]$ and the indirect gap as $\Delta_{ind}=min_k E_2(k)-max_k E_1(k)$. A nonzero direct gap isolates band 1 from band 2 and allows us to assign $C_1$, whereas assigning $C_2$ also requires separation of bands 2 and 3. A common energy window free of bulk modes at every momentum requires a positive indirect gap. When the band extrema occur at different momenta, this window can be narrower than the minimum direct gap. The gap Chern number $C_{gap}$ is the sum of the Chern numbers of the positive-energy bands below the gap. Only band 1 lies below the first gap, so $C_{gap}=C_1$. For the states in Tables S5 and S6 we check both band Chern numbers on two momentum meshes and repeat the calculations from different initial textures (Sec. S13).

To investigate the chiral edge states, we calculate the magnon spectra of strips periodic along $y$ and finite along $x$. In Fig. 4, static compensating fields preserve the bulk spin texture at the boundaries. We also examine freely relaxed edges to assess the influence of boundary reconstruction (Secs. S8 and S9).

# 3 Results

Figures 2 and 3 show the two lowest magnon bands of triangular and honeycomb SkXs at $d/J=1$. As the field increases, we find three phases below $B_{min}$ on each lattice. We locate each transition where the direct gap closes and reopens with a change in the band Chern numbers. The critical fields are $B_{c1}=5.39$ T and $B_{c2}=7.27$ T for the triangular lattice, and $B_{c1}=2.41$ T and $B_{c2}=3.37$ T for the honeycomb lattice (Table S11). A separate implementation reproduces the Chern pairs tested at this DMI ratio (Secs. S12 and S13).

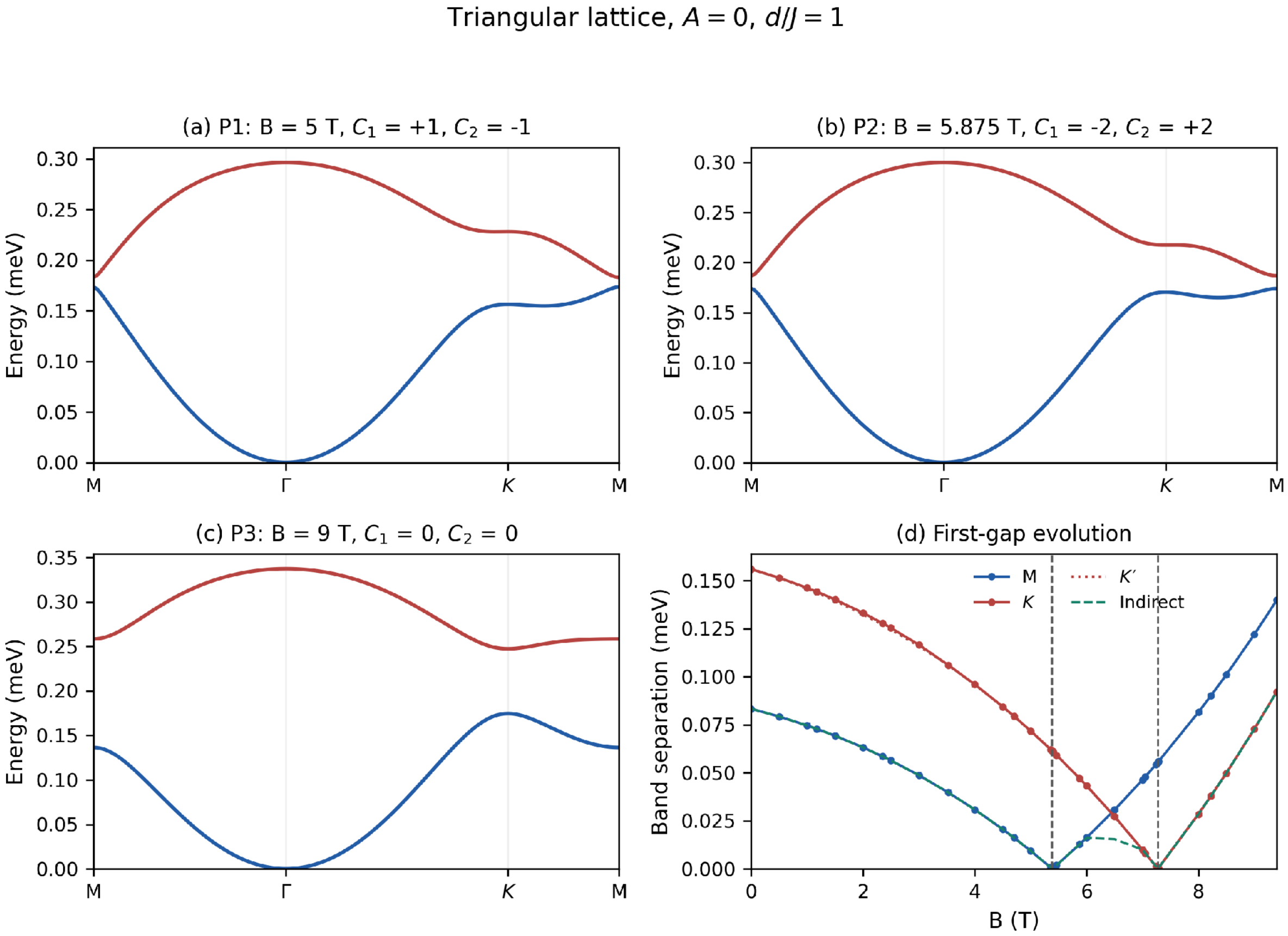

Figure 2. Bulk magnon spectra of the two lowest positive-energy bands along M–$\Gamma$–$K$–M for triangular FM SkXs at $A=0$ and $d/J=1$. Panels (a–c) show the spectra and band Chern numbers for representative states in phases $P_1$, $P_2$ and $P_3$, respectively. Panel (d) compares the direct band separations at M, $K$ and $K'$ with the indirect first gap as functions of the field $B$. The dashed vertical lines mark the critical fields $B_{c1}$ and $B_{c2}$, and the formation field is $B_{min}=9.4$ T.

At low fields, the Chern pair $(C_1,C_2)=(+1,-1)$ identifies phase $P_1$ [Figs. 2(a) and 3(a)]. When a common bulk gap exists, bulk–boundary correspondence [53] predicts a net chiral crossing count of magnitude $|C_{gap}|$ per edge. For $P_1$, $C_{gap}=+1$, so we expect one net crossing per edge, with opposite propagation directions on the two edges of the compensated strips [Fig. 4(a,d)].

At $B_{c1}$, the first direct gap closes at the three inequivalent M points [Figs. 2(d) and 3(d)] and reopens in phase $P_2$ with $(C_1,C_2)=(-2,+2)$ [Figs. 2(b) and 3(b)]. The new gap Chern number, $C_{gap}=-2$, implies that the net direction of propagation reverses on each edge and the net crossing count increases from one to two [Fig. 4(b,e)]. Even when free edges shift the gap in the triangular strip at 5.875 T, the weighted count at the new gap center approaches two net crossings per edge as the strip widens (Sec. S9 and Fig. S4).

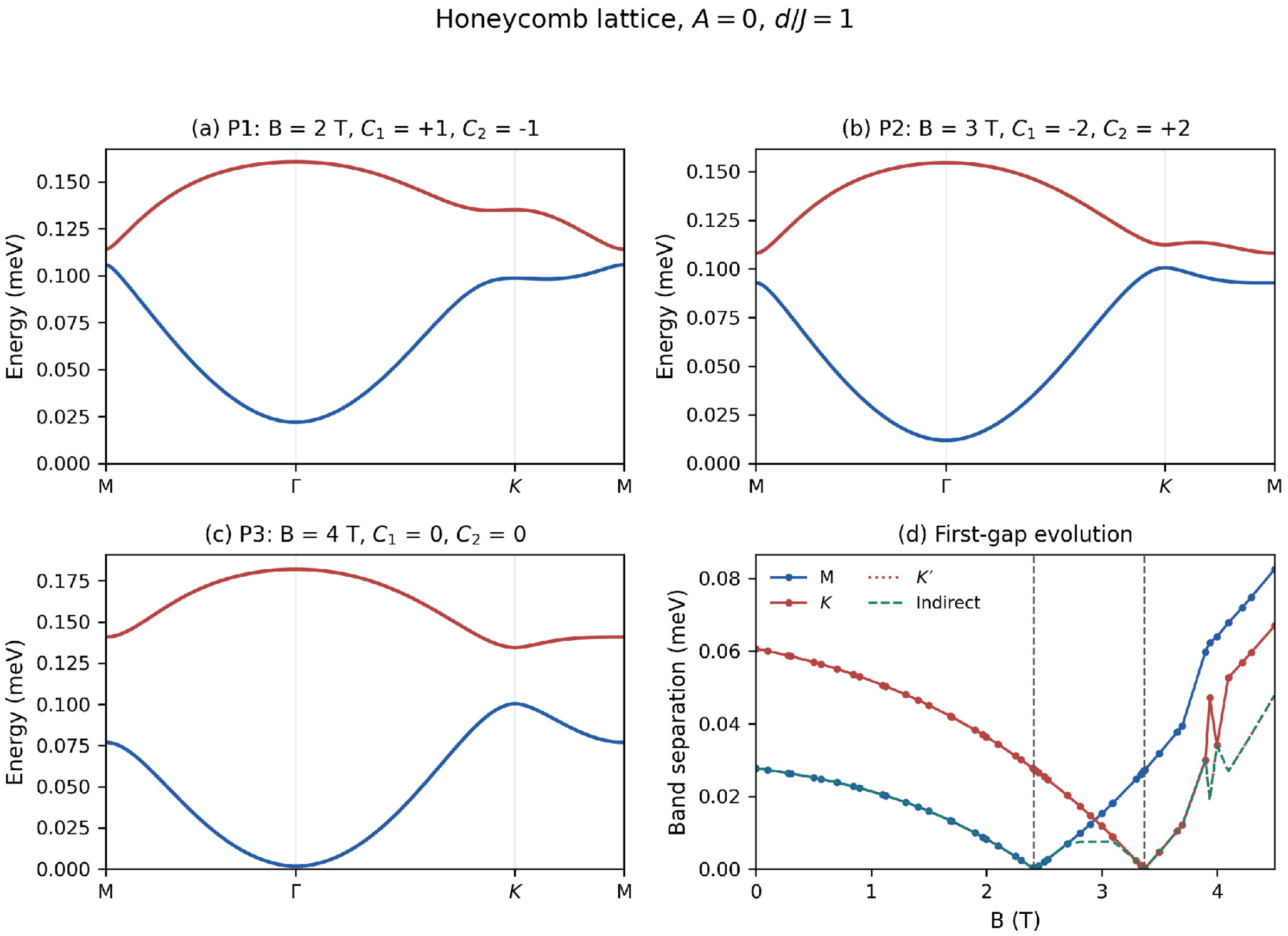

Figure 3. Bulk magnon spectra of the two lowest positive-energy bands along M–$\Gamma$–$K$–M for honeycomb FM SkXs at $A=0$ and $d/J=1$. Panels (a–c) show the spectra and band Chern numbers for representative states in phases $P_1$, $P_2$ and $P_3$, respectively. Panel (d) compares the direct band separations at M, $K$ and $K'$ with the indirect first gap as functions of the field $B$. The dashed vertical lines mark the critical fields $B_{c1}$ and $B_{c2}$, and the formation field is $B_{min}=4.5$ T. The kinks above 3.75 T arise from shifts in the skyrmion core position (Sec. S10).

As the field increases further, the first direct gap closes again at $B_{c2}$, this time at the inequivalent corners $K$ and $K'$. A rotation relates $K$ and $K'$ in the representative triangular and honeycomb textures, so the two crossings occur at the same field. Together they change the Chern number of band 1 by $\Delta C_1=+2$. Beyond this $K/K'$ transition, the gap reopens in the topologically trivial phase $P_3$ with $(C_1,C_2)=(0,0)$ [Figs. 2(c) and 3(c)]. Although $C_{gap}=0$ implies zero net chiral spectral flow [Fig. 4(c,f)], ordinary boundary-localized modes can remain. In Fig. 4(f), for example, two midgap crossings on the same edge have opposite slopes and cancel (Sec. S9).

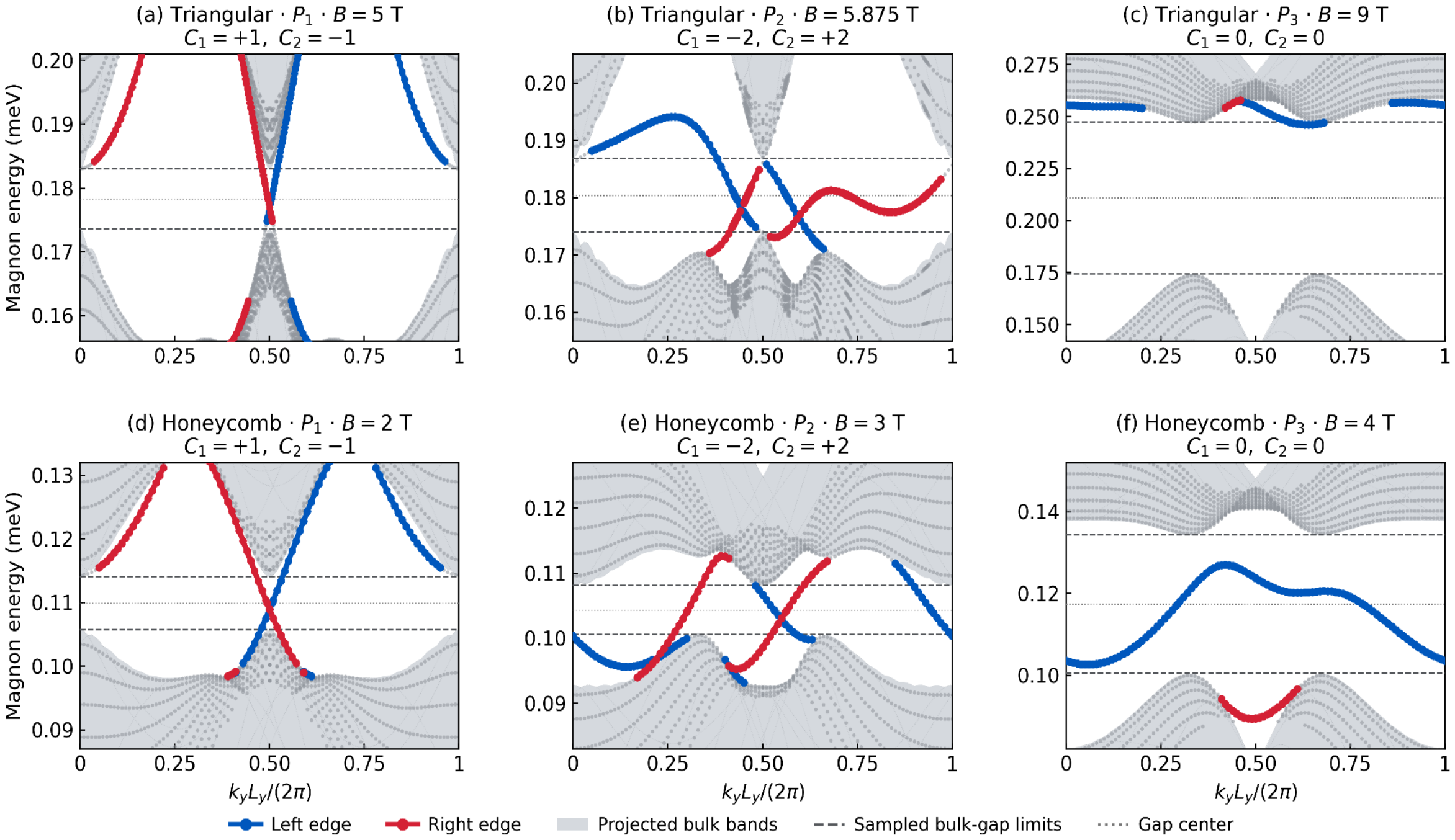

Figure 4. First-gap magnon spectra of triangular (a–c) and honeycomb (d–f) FM SkX strips at $A=0$ and $d/J=1$. The strips are periodic along $y$ and finite along $x$, with static boundary fields that preserve the periodic bulk texture. Blue and red points denote modes localized near the left and right edges, respectively, while gray points show the remaining modes. Gray shading indicates the projected bulk bands. The dashed lines bound the sampled bulk gap, and the dotted line marks its midpoint. At this energy, the signed crossing counts for the left and right edges are +1/−1, −2/+2 and 0/0 in $P_1$, $P_2$ and $P_3$, respectively. Each panel gives the band Chern numbers $(C_1, C_2)$, while the signed counts at the left and right edges equal $C_{gap}$ and $-C_{gap}$, respectively.

To relate the change in each band Chern number to the individual crossings, we define $\Delta C_n = C_n(B_{above}) - C_n(B_{below})$ for increasing field. Although the individual band Chern numbers are undefined at a crossing, the Berry flux through a surface enclosing it determines the transfer between the bands. In the three-dimensional parameter space $(k_x, k_y, B)$, we define the Berry-curvature vector as the curl of the parameter-space Berry connection. Its flux through a closed, outward-oriented surface around an isolated touching gives the integer charge $q_n = \frac{1}{2\pi} \oint \Omega_n \cdot dS$. For $d/J=1$, each inequivalent M point carries $q_1=-1$ and each $K$ or $K'$ point carries $q_1=+1$. Summing over the three edge midpoints and the two corners gives $\Delta C_1=-3$ and +2, respectively. An independent projection of the atomistic Hessian onto the two crossing modes gives the same charges of −1 at M and +1 at each corner (Tables S7 and S15).

Band 2 undergoes the opposite changes, so the transfer between the bands alters the predicted net edge spectral flow while the real-space skyrmion charge remains fixed. When we lower the field as in the continuation protocol, the crossings occur in reverse order and the changes have opposite signs. The $K/K'$ transition then changes the Chern number of band 1 by −2 and the subsequent M transition by +3. These signs follow from the chosen surface orientation and Berry-connection convention and are independent of the sign convention for the real-space skyrmion charge.

The Berry flux gives the Chern number transferred at each crossing. To understand why the two modes can cross without hybridizing, we examine their rotation eigenvalues. For $d/J=1$, the two lowest bands exchange opposite twofold-rotation parities at each M point, while at $K$ and $K'$ they exchange distinct threefold-rotation eigenvalues. As long as the corresponding symmetry is preserved, modes with different rotation eigenvalues cannot mix at the crossing. Together with the unchanged labels at Γ, the twofold and threefold eigenvalues constrain the Chern numbers modulo two and three, respectively [54], while the local flux integrals give the full integer changes (Secs. S5 and S6).

To relate these symmetry exchanges to the spin motion, we project the modes onto angular harmonics. Since the lattice harmonics are nonorthogonal, we identify the dominant component from its projected weight without requiring the weights to sum to unity. In $P_3$, band 1 is predominantly dipolar ($|m|=1$) at Γ, M and $K$. On entering $P_2$, it becomes predominantly quadrupolar ($|m|=2$) at $K$ and $K'$. In $P_1$, the quadrupolar character extends to all three M points. At Γ, by contrast, the quadrupolar mode (band 2) remains within 0.295–0.346 meV on the triangular lattice and 0.154–0.196 meV on the honeycomb lattice throughout the sampled field range. The representative inversions therefore do not arise from softening of this Γ-point mode (Sec. S7).

The field can drive these inversions both directly through the Zeeman term and indirectly by deforming the spin texture. To separate these effects, we compare the slopes of the direct gap just below each transition for relaxed and frozen spin textures. Since a frozen texture is generally nonstationary, its gap slope serves only as a diagnostic of the direct Zeeman contribution. At M, the relaxed slopes are $-2.50 \times 10^{-2}$ and $-2.20 \times 10^{-2}$ meV/T on the triangular and honeycomb lattices, respectively. Freezing the spins reverses the sign of both slopes, giving $+1.55 \times 10^{-3}$ and $+4.28 \times 10^{-4}$ meV/T, respectively. At $K$, the frozen slope is about 20% of the relaxed slope on each lattice. Taken together, the sign change at M and the reduced slope at the corners show that texture deformation dominates the gap evolution near both transitions (Table S9).

Since the gaps depend on the spin texture, we next examine how the transition fields vary with DMI. Figure 5 shows the dominant phases and critical fields on the selected commensurate branches for $0.3 \le d/J \le 1.0$. The lower critical field $B_{c1}$ lies below $B_{min}$ for all sixteen branches, and the upper critical field $B_{c2}$ also lies below $B_{min}$ except on the honeycomb lattice at $d/J=0.9$, where $P_2$ persists up to $B_{min}$. In that case the first gap becomes trivial at about 3.85 T, slightly above $B_{min}=3.65$ T (Sec. S11).

For each lattice and DMI strength, the skyrmion density at formation sets the commensurate magnetic period $L$, which is the integer closest to the inferred period $L_0$ (Table S3). For example, on the triangular lattice at $d/J=0.9$, the estimate $L_0=9.72$ gives $L=10$. At the same field and microscopic couplings, neighboring commensurate periods can even yield opposite signs of the lowest-band Chern number (Fig. S5). With the period held fixed on each branch, increasing and decreasing field sweeps yield identical Chern numbers for both bands at every matched field. Across both lattices and all eight DMI strengths, the transition fields vary, but the dominant phases retain the same Chern pairs of $(+1,-1)$ in $P_1$, $(-2,+2)$ in $P_2$ and, where it occurs below $B_{min}$, $(0,0)$ in $P_3$ (Secs. S4 and S10, Tables S5 and S6).

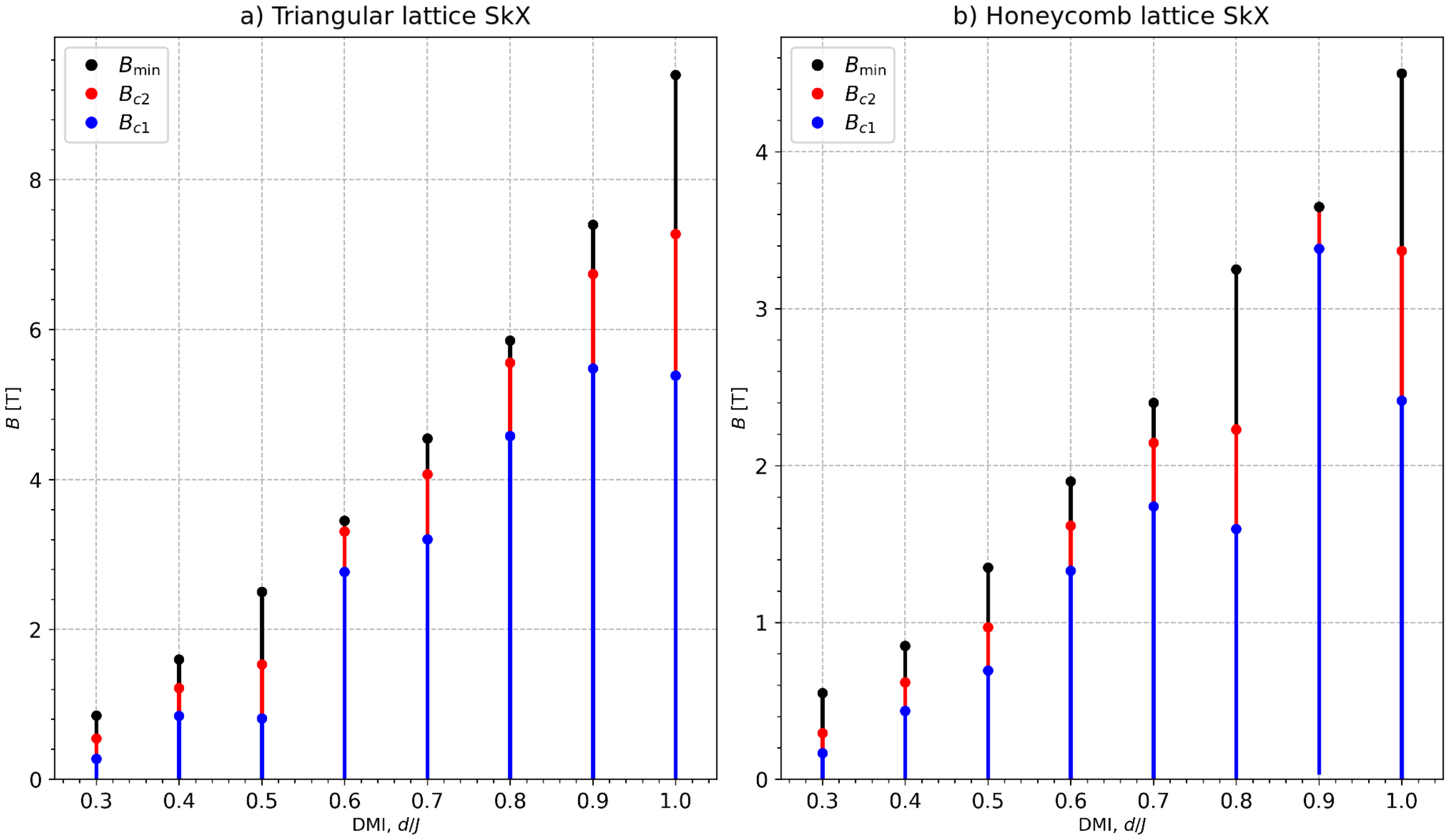

Figure 5. Critical fields of the selected commensurate branches for (a) triangular and (b) honeycomb FM SkXs at $A=0$. Black symbols mark the formation field $B_{min}$, while blue and red symbols mark the critical fields $B_{c1}$ and $B_{c2}$, respectively. Blue, red and black segments represent the dominant phases $P_1$, $P_2$ and $P_3$. The upper critical field $B_{c2}$ marks the onset of $P_3$. On the honeycomb lattice at $d/J=0.9$, the system does not enter $P_3$ for $B \le B_{min}$.

# 4 Discussion

The skyrmion texture supplies a magnetic superlattice even when the underlying triangular lattice has only one spin per atomic unit cell. Although this superlattice can support a topological first magnon gap at low fields, earlier calculations for specific triangular SkXs found a trivial first gap and chiral edge modes at higher energies [25, 26]. On the honeycomb lattice, Ref. [32] identified a lower anisotropy threshold for first-gap edge states within the field range investigated and associated their emergence with a local symmetry of the effective two-band Hamiltonian. By following the SkX below its formation field, we find that the same sequence of first-gap inversions can occur on both lattices at zero single-ion anisotropy. Thus, neither finite single-ion anisotropy nor a honeycomb lattice is essential for these inversions. At $d/J=1$, the distinct rotation eigenvalues of the two modes allow them to cross at the magnetic zone boundary on both lattices.

The location of the band crossings distinguishes these first-gap inversions from the previously studied Br–CCW inversion, in which the modes exchange order at the magnetic zone center [26, 28–30]. Here the two lowest modes exchange predominantly dipolar and quadrupolar character at the zone boundary, where several symmetry-related points contribute to each transition. As the field decreases, the two corner crossings lower the first-band Chern number by two units in total. The three subsequent crossings at the edge midpoints raise it by three units, taking it from −2 to +1. This change of sign reverses the predicted net direction of edge propagation even though the skyrmion charge and density remain fixed.

Whether a SkX retains its period down to the low fields needed to probe this reversal depends in part on how it is prepared. As Fig. 1 shows, lowering the field after preparing a compact SkX preserves the skyrmion count, whereas cooling directly at the final field produces stripe-rich domains. If the period were known in advance, an ideal periodic SkX initialized at the lower field could reach the same local minimum. At fixed Hamiltonian parameters, the stationary texture determines the magnon topology, while the preparation history influences which texture the system reaches. The close agreement in period, magnetization and energy between the simulated and periodic textures supports our choice of periodic cells, but it does not establish the magnon topology of a disordered simulation box.

The field range helps explain why earlier calculations found a trivial first gap. On the triangular lattice at $d/J=1$ and $A=0$, the first gap becomes trivial above $b_{c2} \approx 0.421$, below the formation field $b_{min} \approx 0.544$. For the same parameters, Ref. [30] followed the SkX toward higher fields from this formation field, whereas here we lower the field and access both first-gap transitions. The spectra reported in Ref. [26] at $b=0.80$ and 0.95 also lie above this threshold. The transition fields, however, depend on the DMI, anisotropy and magnetic period (Fig. 5 and Secs. S11 and S12).

Ref. [25] used a lower field, $b=0.36$, together with an easy-axis anisotropy $A/J=0.5$. Without anisotropy, this field would lie in the topological phase $P_2$ of our branch. The anisotropy lowers the upper transition to $b_{c2} \approx 0.278$, so the field lies above it and the first gap is again trivial (Tables S13 and S14).

The trivial first gap reported in these field ranges is therefore compatible with a topological first gap at lower fields. Following the prepared SkX into this regime preserves its density and real-space charge, raising the question of how its energy compares with that of competing magnetic states.

The answer depends in part on whether the period is allowed to vary. For all sixteen lattice–DMI combinations, part of the $P_2$ interval lies above the estimated spiral–SkX energy crossover. This estimate allows neighboring SkX periods to compete and therefore cannot establish the equilibrium range of any one fixed-period branch (Tables S11 and S12). To assess the stability of the specific $P_2$ states in Fig. 4(b,e), we compare their energies directly with those of the optimized spiral and the collinear ferromagnet. At 5.875 T on the triangular lattice and 3 T on the honeycomb lattice, the SkX lies below the spiral by about 7.5 and 3.7 µeV per spin, respectively. Both SkXs also lie below the ferromagnet, showing that a topological first gap can occur in a state favored over both tested alternatives.

At lower fields, the energy ordering reverses for the $P_1$ states in Fig. 4(a,d). At 5 T on the triangular lattice and 2 T on the honeycomb lattice, these states lie above the optimized spiral by about 1.4 and 7.1 µeV per spin, respectively. Their Hessians remain positive definite at the sampled momenta, supporting local stability and hence metastability in both cases.

An experimental test of the predicted reversal would therefore first need to establish whether a compact SkX prepared near $B_{min}$ retains its period as the field decreases into the metastable regime. The observation of long-lived metastable SkXs after field or temperature cycling in several chiral magnets suggests that such a preparation may be feasible [38–42].

If the period persists, the next challenge is to resolve the band crossings at the magnetic zone boundary. Microwave and neutron spectroscopy have resolved collective skyrmion modes [22–24]. Brillouin light scattering on the metastable SkX in $Cu_2OSeO_3$ reached in-plane wavevectors of about 0.048 $nm^{-1}$ [55]. For the periods in Figs. 2 and 3, the distances from $\Gamma$ to $M$ and $K$ are 0.40 and 0.47 $nm^{-1}$ on the triangular lattice and 0.73 and 0.84 $nm^{-1}$ on the honeycomb lattice. Both crossings therefore lie beyond the momentum range of that experiment. A probe with sufficient momentum resolution and range could track the closing of the gap first at the corners and then at the edge midpoints as the field decreases.

Spatially resolved spectroscopy at the boundary could then test the predicted reversal of edge propagation. Resolving the chiral modes requires both the magnon linewidth and the instrumental energy resolution to be smaller than the common bulk gap. The sampled indirect gaps correspond to widths of 0.40–14.4 GHz in $P_1$ and 0.16–3.1 GHz in $P_2$. For the four nontrivial bulk states in Fig. 4, the widths span 1.8–3.1 GHz (0.09–0.15 K). These widths measure the separation of the bulk bands, so the resonance frequencies and the accessible temperature range must be determined separately (Sec. S14).

These requirements are most stringent in $P_2$, where the gaps span only 0.68–12.8 µeV. In ferromagnetic SkXs, spontaneous magnon decay can vary strongly with mode and field [56]. The resulting linewidths lie beyond linear spin-wave theory and could obscure the crossings. Dipolar and magnetoelastic couplings and lattice strain could shift the gaps, while canting at free edges could produce additional localized modes. The short periods considered here place the model in the atomic-scale regime [25]. To assess whether a material in this regime could exhibit resolvable chiral modes, one would need its exchange parameters, anisotropy, thermal stability and magnon lifetimes.

The difficulty of resolving individual edge modes makes the thermal Hall response an appealing alternative probe, although a change in its sign can have several origins. In ferrimagnetic SkXs, for example, a sign change has been predicted on crossing the angular momentum compensation point [57]. In general, the thermal Hall response depends on the Berry curvature and thermal occupation of all bands [12, 15, 58]. A reversal of the net edge propagation in the first gap therefore need not reverse the thermal Hall signal. The thermal Hall conductivity is not quantized and vanishes as the temperature approaches zero. As the temperature rises, additional bands contribute through their increasing thermal populations. For example, the minimum energy of band 3 ranges from 0.29 to 0.64 meV (3.4–7.4 K) across the six bulk states in Fig. 4, setting a scale for its thermal occupation (Table S4).

Even so, measurements in the skyrmion phase of $GaV_4Se_8$ suggest that the thermal Hall response can reveal the influence of a topological lowest magnon band [58]. A complementary study investigated how physical-spin vortices in momentum space are redistributed between magnon bands at topological transitions [59]. For the field-driven inversions in our atomistic nearest-neighbor model, the most direct test would be to resolve the closing of the first positive-energy gap at the zone boundary and the accompanying change in net edge propagation at each transition.

# 5 Conclusion

A ferromagnetic skyrmion crystal on a triangular Bravais lattice can host a topological first magnon gap with only nearest-neighbor exchange and interfacial DMI, even in the absence of single-ion anisotropy. To access this low-field regime, we lower the field from $B_{min}$ and use the skyrmion density at formation to select the commensurate period of the stationary textures. On the representative triangular and honeycomb branches at $d/J=1$, the two lowest bands undergo the same sequence of inversions. At the formation field $B_{min}$, both branches are in phase $P_3$ with $(C_1,C_2)=(0,0)$. As the field decreases through $B_{c2}$, the first gap closes at the two inequivalent corners and reopens in $P_2$ with $(C_1,C_2)=(-2,+2)$. At the lower critical field $B_{c1}$, the gap closes at three edge midpoints and reopens in $P_1$ with $(C_1, C_2) = (+1, -1)$. Where a common bulk gap exists, these successive inversions first produce two net chiral crossings per edge and then one net crossing of opposite chirality.

This change in chirality allows the field to reverse the predicted net direction of edge propagation at fixed skyrmion density and real-space topological charge. In the representative states examined on both lattices, the intermediate-field SkXs lie below both the optimized spiral and the collinear ferromagnet in energy, whereas the low-field SkXs are metastable. Predicting the field range of this reversal requires knowing the period of the prepared crystal and whether it persists as the field decreases. The robustness of these topological phases against structural disorder remains an open question.